\documentclass[aps,prl,reprint,groupedaddress]{revtex4-1}
\usepackage{amsfonts, amssymb, amsmath}
\usepackage{xcolor}
\usepackage{graphicx}
\pdfpagewidth=\paperwidth
\pdfpageheight=\paperheight

\newcommand{\I}{\mathcal{I}}
\newcommand{\IA}{\widehat{\mathcal{I}}_N}
\usepackage[most]{tcolorbox}
\definecolor{restitle}{RGB}{204,214,230}
\definecolor{resbody}{RGB}{240,243,248}
\newtcolorbox{resultbox}[2][]{enhanced, arc=2.5mm, boxrule=0pt, frame hidden,
  colback=resbody, colbacktitle=restitle, coltitle=black, fonttitle=\bfseries,
  title={#2}, boxsep=2pt, left=5pt, right=5pt, top=1pt, bottom=1pt, toptitle=2pt, bottomtitle=2pt,
  before skip=9pt plus 2pt, after skip=9pt plus 2pt, parbox=false,
  before upper={\setlength{\abovedisplayskip}{3pt plus 1pt}\setlength{\belowdisplayskip}{3pt plus 1pt}%
    \setlength{\abovedisplayshortskip}{0pt plus 1pt}\setlength{\belowdisplayshortskip}{3pt plus 1pt}\setlength{\jot}{1pt}},
  #1}
\newcommand{\sub}[1]{\textit{#1.}}

\newif\ifwideformula
\wideformulatrue

\begin{document}

\title{The Exact M5-brane Superconformal Index }

\author{Mathew Bullimore}
\email[]{mathew.r.bullimore@durham.ac.uk}
\affiliation{
Department of Mathematical Sciences, Durham University, Durham DH1 3LE, UK 
}

\author{Rishi Mouland}
\email[]{r.mouland@imperial.ac.uk}
\affiliation{
Abdus Salam Centre for Theoretical Physics, Imperial College London, London SW7 2AZ, UK
}

\date{\today}

\begin{abstract}
\noindent
The superconformal index of the six-dimensional $(2,0)$ theory on $N$ M5-branes has been evaluated only in special limits, or to low orders. We propose an exact formula for it, for every $N$ and generic fugacities: a single explicit sum over $N$ nested Young diagrams, with no integral left to do. It is motivated by a circle reduction to five-dimensional Yang--Mills theory in which, we argue, a Nahm pole freezes the Coulomb branch parameters. We prove the formula for $N=1$, prove its supergravity limit and several others for every $N$, and check its symmetries and its decomposition into superconformal multiplets to high order. From it we derive an exact expansion that we conjecture is the single giant graviton expansion, and conjecture explicit formulae for every term of the double expansion, as counts in the Donaldson--Thomas and stable-pairs theory of $\mathbb{C}^3$. Combined with the five-sphere integral, it leads us to conjecture, and test numerically, that in the regime in which AdS$_7$ black holes dominate, the $1/N$ expansion of the logarithm of the index stops at order $N^0$, with a matching formula to all orders in the Cardy limit. Details are given in three companion papers.
\end{abstract}

\maketitle

\section{I. Introduction}

The six-dimensional $(2,0)$ theory arises on $N$ coincident M5-branes in M-theory~\cite{Witten:1995zh,Strominger:1995ac}, and is dual to M-theory on AdS$_7\times S^4$~\cite{Maldacena:1997re}. It lives in the highest dimension that allows superconformal symmetry~\cite{Nahm:1977tg}, and its compactifications give rise to a vast array of lower-dimensional superconformal theories~\cite{Gaiotto:2009we,Gaiotto:2009hg,Alday:2009aq}.

Its BPS states are counted by the superconformal index~\cite{Kinney:2005ej,Bhattacharya:2008zy}. The index is hard to compute: the theory has no weak-coupling limit and no known Lagrangian. One can make progress by reducing on a circle to five-dimensional Yang--Mills theory, which is conjectured to capture every BPS state~\cite{Douglas:2010iu,Lambert:2010iw,Kim:2011mv}. Localisation there turns the index into an integral over Coulomb branch parameters, the five-sphere integral~\cite{Kim:2012ava,Kim:2012qf,Lockhart:2012vp}, or into a sum over fluxes of such integrals~\cite{Kim:2012tr,Kim:2013nva}. Neither has been evaluated beyond special limits and low orders at small $N$.

Here we propose an exact formula for the index, Eq.~\eqref{eq: formula}, for every $N$ and generic fugacities: a single sum over sequences of $N$ nested Young diagrams, with no integral. Our argument follows the strategy of earlier work, with one difference: we reduce on a circle that shrinks on a codimension-two locus. A Weyl rescaling turns this locus into a boundary of the five-dimensional space, where, we argue, a Nahm pole~\cite{Witten:2011zz,Cordova:2016cmu} freezes the Coulomb branch parameters, leaving only an instanton sum.

The formula is a conjecture. We prove it for a single M5-brane~\cite{Bhattacharya:2008zy}, and for $N>1$ test it against every limit in which the index is known in closed form: the half-BPS and twisted limits~\cite{Gaiotto:2021xce,Hayashi:2024aaf}, the limits governed by a chiral algebra~\cite{Kim:2012ava,Kim:2012qf,Beem:2014kka}, and supergravity at large $N$~\cite{Bhattacharya:2008zy}. It reproduces each, some by proof for every $N$ and the others order by order at small $N$. It also has the symmetries required of the index, one by proof and the rest in every case tested, and decomposes into superconformal multiplets to the orders checked (Table~\ref{tab: checks}).

The index encodes the entropy of supersymmetric black holes in AdS$_7$, through its growth at large $N$ and in the Cardy limit. So far that growth has been inferred only indirectly~\cite{Hosseini:2018dob,Choi:2018hmj,Kantor:2019lfo,Nahmgoong:2019hko,Ohmori:2021dzb,Chen:2026fpe}; an explicit formula gives a direct way to test such predictions. It also opens the way to explicit expressions for the giant graviton expansion~\cite{Arai:2020uwd,Gaiotto:2021xce,Imamura:2022aua}, and so to understanding how BPS states are organised in M-theory.

This paper summarises three companion papers. The first~\cite{Bullimore:PaperI} gives the formula, the argument for it and its tests (Sections~II--IV). The second~\cite{Bullimore:PaperII} derives from the formula an exact expansion, conjectured to be the single giant graviton expansion. It also conjectures two explicit formulae for every term of the double expansion, known before only in limits or order by order, with proofs in special cases and checks to high order. All are counts in enumerative geometry (Section~V). The third~\cite{Bullimore:PaperIII} starts from a residue of the five-sphere integral. It conjectures the asymptotics of the index at large $N$ and in the Cardy limit to all perturbative orders, tests them numerically with the formula, and interprets the large-$N$ result in M-theory (Section~VI).

\section{II. The formula}

The low-energy theory on $N$ coincident M5-branes is the six-dimensional $\mathcal{N}=(2,0)$ superconformal field theory of type $A_{N-1}$, together with a free tensor multiplet describing the centre of mass~\cite{Witten:1995zh,Strominger:1995ac}. Its symmetry algebra $\mathfrak{osp}(8^*|4)$ contains the conformal algebra $\mathfrak{so}(6,2)$ and the R-symmetry algebra $\mathfrak{so}(5)$. States of the theory on the unit $S^5$ carry energy $E$, angular momenta $J_1,J_2,J_3$ in the three orthogonal planes of $\mathbb{R}^6\supset S^5$, and R-charges $R_1,R_2$ in two orthogonal planes of the transverse $\mathbb{R}^5$. Let $\mathcal{Q}$ be the supercharge with $J_{1,2,3}=-\tfrac{1}{2}$ and $R_{1,2}=\tfrac{1}{2}$, which satisfies
\begin{equation}
  \{\mathcal{Q},\mathcal{Q}^\dagger\}=E-2(R_1+R_2)-(J_1+J_2+J_3)\,.
  \label{eq: BPS bound}
\end{equation}
The superconformal index~\cite{Kinney:2005ej,Bhattacharya:2008zy} is
\begin{equation}
  \mathcal{I}_N=\mathrm{Tr}\,(-1)^F p_1^{J_1}p_2^{J_2}Q^{J_3}x^{R_1}y^{R_2}\,,\quad xy=p_1p_2Q\,,
  \label{eq: index}
\end{equation}
where $F$ is the fermion number and the trace is over the states annihilated by $\mathcal{Q}$ and $\mathcal{Q}^\dagger$. The index of the $A_{N-1}$ theory alone is $\mathcal{I}_N/\mathcal{I}_1$, with $\mathcal{I}_1$ the index of the free tensor multiplet.

\ifwideformula
\begin{widetext}
\begin{resultbox}[width=\textwidth]{Conjecture 1 (Instanton formula)}
For every $N\ge 1$,
\begin{equation}
  \mathcal{I}_N=\mathrm{PE}\bigg[\frac{x-p_1p_2}{(1-p_1)(1-p_2)}\sum_{k=0}^{N-1}x^k\bigg]\sum_{Y_1\subseteq\,\cdots\,\subseteq Y_N}Q^{|Y|}\,\prod_{i,j=1}^{N}\,\prod_{s\in Y_i}\frac{\big(1-X_{ij}(s)/x\big)\big(1-X_{ij}(s)\,x/(p_1p_2)\big)}{\big(1-X_{ij}(s)\big)\big(1-X_{ij}(s)/(p_1p_2)\big)}\,,
  \label{eq: formula}
\end{equation}
where
\begin{equation}
  X_{ij}(s)=x^{\,i-j}\,p_1^{-L_{Y_j}(s)}\,p_2^{A_{Y_i}(s)+1}\,.
  \label{eq: X}
\end{equation}
\end{resultbox}
\end{widetext}
\else
\begin{align}
  \mathcal{I}_N={}&\mathrm{PE}\bigg[\frac{x-p_1p_2}{(1-p_1)(1-p_2)}\sum_{k=0}^{N-1}x^k\bigg]\sum_{Y_1\subseteq\,\cdots\,\subseteq Y_N}Q^{|Y|} \nonumber\\
  &\times\prod_{i,j=1}^{N}\,\prod_{s\in Y_i}\frac{\big(1-X_{ij}(s)/x\big)\big(1-X_{ij}(s)\,x/(p_1p_2)\big)}{\big(1-X_{ij}(s)\big)\big(1-X_{ij}(s)/(p_1p_2)\big)}\,,
  \label{eq: formula}\\
  X_{ij}(s)={}&x^{\,i-j}\,p_1^{-L_{Y_j}(s)}\,p_2^{A_{Y_i}(s)+1}\,.
  \label{eq: X}
\end{align}
\fi
\noindent Here $\mathrm{PE}[g]=\exp\big(\sum_{n\ge 1}\frac{1}{n}\,g_n\big)$ is the plethystic exponential, where $g_n$ is $g$ with every fugacity raised to the power $n$. The sum is over all sequences of $N$ Young diagrams, possibly empty, with each contained in the next, and $|Y|=\sum_i|Y_i|$ is their total number of boxes. For a box $s$ in row $r$ and column $c$, and a Young diagram $Y$ with rows of length $\lambda_1\ge\lambda_2\ge\cdots$ and columns of length $\lambda'_1\ge\lambda'_2\ge\cdots$, we write $A_Y(s)=\lambda_r-c$ and $L_Y(s)=\lambda'_c-r$ for the arm and leg lengths of $s$; $L_{Y_j}(s)$ is negative when $s\notin Y_j$. The sum over diagrams is a power series in $Q$, whose coefficients are rational functions of $p_1$, $p_2$ and $x$.

\section{III. Motivation}

M5-branes wrapped on a circle become D4-branes, described by five-dimensional maximally supersymmetric $U(N)$ Yang--Mills theory, in which instantons carry the momentum around the circle~\cite{Douglas:2010iu,Lambert:2010iw,Kim:2011mv}. Its partition function can be computed by supersymmetric localisation~\cite{Pestun:2007rz}. The supercharge used for this squares to a combination of rotations, and the path integral collapses to contributions from the circles that these rotations leave fixed. Near each such circle the space looks like $\mathbb{R}^4\times S^1$, and the circle contributes a Nekrasov partition function~\cite{Nekrasov:2002qd,Nekrasov:2003rj}: a perturbative factor times a sum over instantons at the origin of $\mathbb{R}^4$. Localisation does not determine the constant value of $\sigma$, one of the theory's adjoint scalars, complexified by the gauge field along the fixed circle. Its eigenvalues $\sigma_1,\dots,\sigma_N$ are the Coulomb branch parameters of the Nekrasov partition functions.

For the index on $S^1\times S^5$ we are free to choose which circle to reduce on. Earlier work reduced on the thermal circle, giving Yang--Mills theory on $S^5$~\cite{Kim:2012ava,Kim:2012qf,Lockhart:2012vp}, or on the Hopf fibre of $S^5$, giving it on $S^1\times\mathbb{CP}^2$~\cite{Kim:2012tr,Kim:2013nva}. Neither circle shrinks anywhere, so the five-dimensional space is compact, with no boundary. Nothing then determines the Coulomb branch parameters, which must be integrated over, together with a sum over fluxes on $\mathbb{CP}^2$. In both cases there are three fixed circles, so the integrand contains three Nekrasov partition functions. The contour is delicate, and the integral has not been evaluated in general.

We instead reduce on a circle that does shrink. To describe it, recall that the index is computed on $S^1\times S^5$, which is conformal to flat $\mathbb{R}^6$ with its radial direction made periodic to form the thermal circle. Let $w_1,w_2,w_3$ be complex coordinates on $\mathbb{R}^6$, whose phases are rotated by $J_1,J_2,J_3$. Our circle is the phase $\theta$ of $w_3=re^{i\theta}$, combined with the R-symmetry rotation $R_2$ to preserve supersymmetry. It is generated by $J_3+R_2$, and eliminating $y$ from \eqref{eq: index} gives
\begin{equation}
  \mathcal{I}_N=\mathrm{Tr}\,(-1)^F p_1^{J_1+R_2}p_2^{J_2+R_2}Q^{J_3+R_2}x^{R_1-R_2}\,,
  \label{eq: index without y}
\end{equation}
so $Q$ counts momentum around this circle and is therefore the instanton fugacity. The rotations weighted by $p_1$ and $p_2$ become Nekrasov's Omega background, and $x$ is the fugacity for the mass of an adjoint hypermultiplet, which makes the theory \mbox{$\mathcal{N}=1^*$}.

\begin{figure}[t]
\includegraphics[width=\columnwidth]{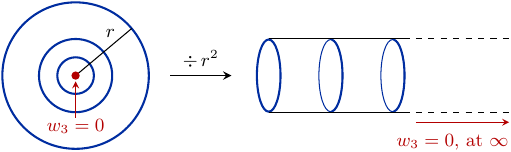}
\caption{The plane of $w_3=re^{i\theta}$. Left: in flat $\mathbb{R}^6$ the circle we reduce on (blue) has length $2\pi r$ and shrinks at $w_3=0$. Right: in AdS$_5\times S^1$, reached by dividing the metric by $r^2$, the plane is a cylinder: the circle has constant length, and $w_3=0$ is infinitely far away, on the boundary of AdS$_5$.}
\label{fig: reduction}
\end{figure}

The circle has length $2\pi r$, so it shrinks on the codimension-two locus $w_3=0$ (Fig.~\ref{fig: reduction}). Since the six-dimensional theory is conformal, we may rescale the metric until the circle has constant size: dividing the flat metric by $r^2$ gives
\begin{equation}
  \frac{|dw_1|^2+|dw_2|^2+dr^2}{r^2}+d\theta^2\,,
  \label{eq: rescaled metric}
\end{equation}
which is hyperbolic space, or Euclidean AdS$_5$, times a circle. The thermal identification rescales $(w_1,w_2,r)$ by a common factor, an isometry of \eqref{eq: rescaled metric}, so AdS$_5$ becomes thermal AdS$_5$, a four-ball times the thermal circle. The boundary of thermal AdS$_5$, infinitely far away, is the locus $w_3=0$ where our circle originally shrank. Unlike the earlier reductions, ours gives Yang--Mills theory on a space with a boundary, which requires a boundary condition.

This boundary condition is known from related reductions~\cite{Witten:2011zz,Cordova:2016cmu}: near the locus where the circle shrinks, the scalar fields diverge in a prescribed way, a Nahm pole. After the rescaling, the pole becomes fixed boundary values of the scalars at the boundary of AdS$_5$, just as a Coulomb branch expectation value is fixed at infinity on $\mathbb{R}^4$. The Coulomb branch parameters $\sigma_i$ are therefore boundary data, not integration variables. Requiring the boundary value of the hypermultiplet scalar to be supersymmetric then fixes them at
\begin{equation}
  e^{\sigma_i-\sigma_j}=x^{\,i-j}\,.
  \label{eq: frozen point}
\end{equation}

The rotations weighted by $p_1$ and $p_2$ fix only the thermal circle at the centre of the four-ball, so there is one Nekrasov partition function in place of three. For general $\sigma_i$ its instanton sum is the sum in \eqref{eq: formula} extended to all sequences of $N$ Young diagrams, with $x^{\,i-j}$ in \eqref{eq: X} replaced by $e^{\sigma_i-\sigma_j}$. At the frozen point \eqref{eq: frozen point} every term vanishes unless each diagram is contained in the next, which leaves exactly the sum in \eqref{eq: formula}. In place of the perturbative factor, which is singular at this point, we take the plethystic exponential in \eqref{eq: formula}: it counts the modes that the pole leaves massless, $N$ towers weighted by $1,x,\dots,x^{N-1}$. That the massive modes cancel in the index is the one step of the argument that we have not shown. The details and assumptions are given in~\cite{Bullimore:PaperI}.

\section{IV. A summary of checks}

If Conjecture~1 is correct, the formula~\eqref{eq: formula} must reproduce every known property of the index. Some of these we prove for every $N$. The rest we check at small $N$~\cite{Bullimore:PaperI}, expanding in powers of $t$ with $p_1,p_2,Q$ of order $t^2$ and $x,y$ of order $t^3$. Table~\ref{tab: checks} gives the status of each.

\begin{table}[t]
\caption{Tests of the formula~\eqref{eq: formula}. ``Proved'' means for every $N$ unless a value is given. The other properties are checked for $2\le N$ up to the value shown, in exact arithmetic or at random points modulo primes, through the orders shown, listed by increasing $N$.}
\label{tab: checks}
\begin{ruledtabular}
\begin{tabular}{lll}
Property of the index & Status & Order \\
\hline
Free tensor multiplet, $N=1$ & proved & \\
Exchange of $p_1$ and $p_2$ & proved & \\
Full hidden symmetry & $N\le 4$ & $t^{32},t^{38},t^{20}$ \\
Superconformal multiplets & $N\le 8$ & $t^{38}$ \\
Half-BPS, twisted limits at fixed $x$ & proved & \\
Twisted limits at fixed $y$ & $N\le 5$ & $t^{42},t^{38},t^{34},t^{28}$ \\
Chiral limits $x=p_{1,2}$, $y=Q$ & proved & \\
Chiral limits $y=p_{1,2}$, $x=Q$ & $N\le 4$ & $q^{9},q^{7},q^{5}$ \\
Supergravity, $N\to\infty$ & proved & \\
Single giant gravitons (Sec.~V) & $N\le 5$ & $t^{6N+8}$ \\
\end{tabular}
\end{ruledtabular}
\end{table}

\sub{Free tensor multiplet} For $N=1$ the sum over diagrams is known in closed form~\cite{Carlsson:2013jka}, and the formula gives the index of the free tensor multiplet~\cite{Bhattacharya:2008zy},
\begin{equation}
  \mathcal{I}_1=\mathrm{PE}\bigg[\frac{x+y-p_1p_2-p_1Q-p_2Q+p_1p_2Q}{(1-p_1)(1-p_2)(1-Q)}\bigg]\,.
  \label{eq: free tensor}
\end{equation}

\sub{Hidden symmetry} The index $\mathcal{I}_1$ is unchanged when $p_1,p_2,Q$ are permuted, and when $x$ and $y$ are exchanged. The index~\eqref{eq: index} must have this symmetry for every $N$: these are the Weyl reflections of the rotation and R-symmetry groups that preserve $\mathcal{Q}$. Most of it is hidden in~\eqref{eq: formula}, which rests on a choice of one of six equivalent circles. The exchange of $p_1$ and $p_2$, which transposes every Young diagram, is proved for every $N$. We check the full symmetry for $N\le 4$.

\sub{Superconformal multiplets} A stronger test uses the multiplets of the superconformal algebra. An index fixes them only up to recombination, but each recombination class has a definite character~\cite{Buican:2016hpb,Cordova:2016emh}. The plethystic exponential in \eqref{eq: formula} is the contribution at $Q=0$ of the half-BPS multiplets generated by $N$ operators, with $R_1=1,\dots,N$. Once these multiplets are removed, the single-particle content of the formula is an integer combination of characters of genuine multiplets only, and in the index itself each class appears with a multiplicity of definite sign, for $N\le 8$. Each character has the full symmetry, so this tests the hidden symmetry again.

\sub{Half-BPS and twisted limits} Sending $p_1$, $p_2$ and $Q$ to zero at fixed $x$ leaves only the half-BPS states, generated by the $N$ operators above, so the index must become $\mathrm{PE}[x+x^2+\dots+x^N]$. In \eqref{eq: formula} this is immediate: the sum over diagrams becomes $1$, and the plethystic exponential becomes $\mathrm{PE}[x+\dots+x^N]$. The twisted limits~\cite{Gaiotto:2021xce,Hayashi:2024aaf} instead keep $x$ and one of $p_1,p_2,Q$, which we call $a$, and send the other two to zero. The index is then predicted to be \mbox{$\prod_{k=1}^{N}\prod_{n\ge 0}(1-x^ka^n)^{-1}$}, and we prove that \eqref{eq: formula} reduces to this for each $a$. The same limits with $y$ in place of $x$ are checked for $N\le 5$.

\sub{Chiral algebra limits} Setting $x$ or $y$ equal to one of $p_1,p_2,Q$, which we call $q$, leaves a protected set of operators that form a two-dimensional chiral algebra~\cite{Beem:2014kka}, and the index becomes its vacuum character. For the $A_{N-1}$ theory the algebra is conjectured to be $W_N$, with currents of spins $2,\dots,N$, and the free tensor multiplet adds a current of spin one. The index should therefore reduce to~\cite{Kim:2012ava,Kim:2012qf}
\begin{equation}
  \chi_N(q)=\mathrm{PE}\bigg[\sum_{k=1}^{N}\frac{q^k}{1-q}\bigg]=\prod_{n\ge1}\frac{1}{(1-q^n)^{\min(n,N)}}\,.
  \label{eq: W character}
\end{equation}
The six limits are not on the same footing in the formula. At $x=p_1$ or $x=p_2$ every term with at least one box has more vanishing factors in its numerator than in its denominator, and the plethystic exponential is $\chi_N$. At $y=Q$, that is $x=p_1p_2$, the plethystic exponential is~$1$ and each sequence of diagrams contributes $Q^{|Y|}$. Stacked with $Y_N$ at the bottom and $Y_1$ on top, the diagrams form a plane partition, a three-dimensional Young diagram, of height at most $N$, and MacMahon's generating function for these~\cite{MacMahon:1916} is $\chi_N(Q)$. This proves three of the six limits for every $N$. We check the other three for $N\le 4$.

\sub{Supergravity} At large $N$ the index must approach that of a gas of gravitons on \mbox{AdS$_7\times S^4$}~\cite{Bhattacharya:2008zy}. Including the free tensor multiplet, this is
\begin{equation}
  \mathcal{I}_\infty=\mathrm{PE}\bigg[\frac{\mathrm{PE}[h]-1+p_1p_2Q}{(1-p_1)(1-p_2)(1-Q)}\bigg]\,,
  \label{eq: supergravity}
\end{equation}
with $h=x+y-p_1p_2-p_1Q-p_2Q$. As $N\to\infty$ the bound on the height of the plane partitions disappears, and the sum over all plane partitions is the equivariant K-theoretic Donaldson--Thomas partition function of $\mathbb{C}^3$, conjectured in~\cite{Nekrasov:2004vv} and proved in~\cite{Okounkov:2015spn}. With it we prove that \eqref{eq: formula} converges to $\mathcal{I}_\infty$, order by order in $t$.

\section{V. Giant graviton expansions}

At finite $N$ the index differs from $\mathcal{I}_\infty$ by terms that are exponentially small in $N$. They are attributed to giant gravitons~\cite{McGreevy:2000cw}: M2-branes that wrap a two-sphere in $S^4$ and carry the R-charge $R_1$ or $R_2$. Their expansion~\cite{Gaiotto:2021xce} comes in two forms. The single expansion~\cite{Imamura:2022aua,Fujiwara:2023bdc} is over the giants carrying $R_1$ alone,
\begin{equation}
  \frac{\mathcal{I}_N}{\mathcal{I}_\infty}=\sum_{m\ge 0}x^{mN}\,\mathcal{I}^{\mathrm{M2}}_m\,,
  \label{eq: single}
\end{equation}
where $\mathcal{I}^{\mathrm{M2}}_m$ is the index of $m$ coincident giants, and the sum is resummed as a function of $x^N$ before it is expanded in $t$. The double expansion~\cite{Arai:2020uwd,Imamura:2021ytr,Hayashi:2024aaf} is over both kinds,
\begin{equation}
  \frac{\mathcal{I}_N}{\mathcal{I}_\infty}=\sum_{k,\ell\ge 0}x^{kN}y^{\ell N}\,G_{k\ell}\,,
  \label{eq: giant gravitons}
\end{equation}
where $G_{00}=1$ and $G_{k\ell}$, which does not depend on $N$, is the index of the fluctuations of $k$ giants carrying $R_1$ and $\ell$ carrying $R_2$. The single-giant terms $G_{10}$ and $G_{01}$ are known~\cite{Arai:2020uwd}, and the formula agrees with them for $N\le 5$ (Table~\ref{tab: checks}).

From the formula we derive an exact expansion in powers of $x^N$, which we conjecture is the single expansion, and we conjecture two explicit forms of the double expansion, all as counts in enumerative geometry~\cite{Bullimore:PaperII}.

The forms below share one geometry. The two kinds of giant wrap two-spheres in $S^4$ that meet at two points. There the ten directions of space split into five planes, with weights $p_1,p_2,Q$ in AdS$_7$ and $x^{-1},y^{-1}$ in $S^4$. Each form counts boxes in a copy of $\mathbb{C}^3$ spanned by three of these planes (Table~\ref{tab: forms}), in which a stack of giants can appear as a leg: an infinite column of boxes whose cross-section is a Young diagram.

\sub{Single expansion} Stacked as in Section~IV, a sequence of nested diagrams is a plane partition $\pi$ of height at most $N$, and \eqref{eq: formula} then depends on $N$ only through $x^N$.

\begin{resultbox}{Plane-partition form}
The formula \eqref{eq: formula} is
\begin{align}
  \frac{\mathcal{I}_N}{\mathcal{I}_\infty}&{}=\Xi\big(x^N\big)\,,\label{eq: single form}\\
\intertext{where}
  \Xi(X)&{}=\big\langle\mathrm{PE}[X\,O]\big\rangle\,.\label{eq: Xi}
\end{align}
\end{resultbox}
\noindent This is an identity, not a conjecture: a rewriting of the sum in \eqref{eq: formula}, with $\mathcal{I}_\infty$ as found in Section~IV. Here $X$ is a formal variable, and
\begin{align}
  \langle F\rangle&{}=\frac{\sum_{\pi}Q^{|\pi|}\,w_\pi\,F_\pi}{\sum_{\pi}Q^{|\pi|}\,w_\pi}\label{eq: bracket}
\end{align}
is the average over all plane partitions with the weight $w_\pi$ of the K-theoretic Donaldson--Thomas theory of $\mathbb{C}^3$~\cite{Nekrasov:2004vv,Okounkov:2015spn}, here with weights $p_1$, $p_2$ and $x^{-1}$. The insertion is
\begin{align}
  O_\pi&{}=\Big(1-\frac{p_1p_2}{x}\Big)\,\chi(I_\pi)\,,\label{eq: O}
\end{align}
where $\chi(I_\pi)$, the character of the ideal of $\pi$, is the sum of the weights of the boxes not in $\pi$, a rational function. So $\Xi$ is an expectation value in Donaldson--Thomas theory, and at $X=x^N$ its insertion vanishes on the plane partitions of height above $N$. Each coefficient of $X^m$ in $\Xi$ is rational in $x$ and has no expansion in $t$; in \eqref{eq: single form} the sum over $m$ is taken first.

We conjecture that these coefficients are sums over legs.

\begin{resultbox}{Conjecture 2 (M2-brane form)}
Coefficient by coefficient in $X$, $Q$ and $p_2$,
\begin{equation}
  \Xi(X)=\sum_{\lambda}X^{|\lambda|}\,C_\lambda\,P_\lambda(Q)\,P_\lambda(p_2)\,.
  \label{eq: membrane form}
\end{equation}
\end{resultbox}
\noindent This form uses the $\mathbb{C}^3$ with weights $p_1$, $x^{-1}$ and $y^{-1}$, in which the leg $\lambda$ is a stack of giants carrying $R_1$. Here $C_\lambda$ is an explicit product, a function of a leg and of the weights of its $\mathbb{C}^3$, and $P_\lambda$ is the stable-pairs vertex~\cite{Pandharipande:2007kc,Nekrasov:2014nea} with the leg $\lambda$, taken at $Q$ and at $p_2$, the weights of the two planes normal to this $\mathbb{C}^3$. The coefficient of $X^m$ then has the form of the factorised index of the theory of $m$ coincident M2-branes~\cite{Hayashi:2022ldo}, a sum over vacua of products of two holomorphic blocks~\cite{Choi:2019zpz,Crew:2020psc}. We have checked this against the integral form of that index for $m\le 6$. This identifies $\Xi$ with the expansion~\eqref{eq: single}. Since \eqref{eq: membrane form} is symmetric under the exchange of $p_2$ and $Q$, Conjecture~2 would make each coefficient of $\Xi$ symmetric too, another part of the hidden symmetry.

\sub{Double expansions} Adding the giants carrying $R_2$ gives two forms.

\begin{resultbox}{Conjecture 3 (One-leg form)}
For every $N\ge 1$,
\begin{align}
  \frac{\mathcal{I}_N}{\mathcal{I}_\infty}&{}=\Xi_{\mathrm{one}}\big(x^N,y^N\big)\,,\label{eq: one-leg form}\\
\intertext{where}
  \Xi_{\mathrm{one}}(X,Y)&{}=\sum_{\mu}Y^{|\mu|}\,C_\mu\,\big\langle\mathrm{PE}[X\,\Omega_\mu]\big\rangle_\mu\,.\label{eq: one-leg}
\end{align}
\end{resultbox}
\noindent This form uses the $\mathbb{C}^3$ of the plane partitions, in which the leg $\mu$ is a stack of giants carrying $R_2$; $C_\mu$ is the product above, for this leg. The bracket sums over the boxes added around the leg and those removed from it, a Donaldson--Thomas and a stable-pairs vertex~\cite{Kuhn:2023koa} coupled by the insertion $\Omega_\mu$, with the analytic continuation of~\cite{Imamura:2022aua,Ezroura:2024wmp}. The power of $X$ again counts the giants carrying $R_1$.

\begin{resultbox}{Conjecture 4 (Two-leg form)}
For every $N\ge 1$,
\begin{align}
  \frac{\mathcal{I}_N}{\mathcal{I}_\infty}&{}=\Xi_{\mathrm{two}}\big(x^N,y^N\big)\,,\label{eq: two-leg form}\\
\intertext{where}
  \Xi_{\mathrm{two}}(X,Y)&{}=\sum_{\lambda,\mu}X^{|\lambda|}Y^{|\mu|}\,C_\lambda C_\mu\nonumber\\
  &\qquad\times P_{\lambda\mu}(p_1)\,P_{\lambda\mu}(p_2)\,.\label{eq: two-leg}
\end{align}
\end{resultbox}
\noindent This form uses the $\mathbb{C}^3$ with weights $x^{-1}$, $y^{-1}$ and $Q$, in which both kinds of giant are legs. Here $C_\lambda$ and $C_\mu$ are the same product, for each leg of this $\mathbb{C}^3$, and $P_{\lambda\mu}$ is the stable-pairs vertex with the two legs, taken at $p_1$ and at $p_2$, the weights of the two normal planes, once for each of the two points where the giants meet. There is no insertion and no continuation, and $x$ and $y$ enter symmetrically.

\begin{table}[t]
\caption{The four forms. Each is a count in a copy of $\mathbb{C}^3$ with the weights shown; the last two columns say how the giants carrying $R_1$ and $R_2$ enter. DT: Donaldson--Thomas; PT: stable pairs.}
\label{tab: forms}
\begin{ruledtabular}
\begin{tabular}{lllll}
Form & Weights & Vertex & $R_1$ & $R_2$ \\
\hline
Plane-partition & $p_1,p_2,x^{-1}$ & DT & insertion & -- \\
M2-brane & $p_1,x^{-1},y^{-1}$ & PT & leg $\lambda$ & -- \\
One-leg & $p_1,p_2,x^{-1}$ & DT, PT & insertion & leg $\mu$ \\
Two-leg & $x^{-1},y^{-1},Q$ & PT & leg $\lambda$ & leg $\mu$ \\
\end{tabular}
\end{ruledtabular}
\end{table}

In Conjectures~3 and~4 the right-hand side is expanded in $X$ and $Y$; that it converges order by order in $t$ is part of the conjecture. The coefficient of $X^kY^\ell$ is then $G_{k\ell}$. Neither conjecture relies on Conjecture~1. Given it, they say that $\Xi(x^N)$, $\Xi_{\mathrm{one}}(x^N,y^N)$ and $\Xi_{\mathrm{two}}(x^N,y^N)$ are equal for every $N$, and it follows that $\Xi_{\mathrm{one}}$ and $\Xi_{\mathrm{two}}$ agree coefficient by coefficient. The term of $\Xi_{\mathrm{one}}$ with no leg is $\Xi$ continued one term at a time, and the legs supply the terms with $\ell\ge 1$. We expect this relation to be Brion's theorem~\cite{Brion:1988} for the polytope of plane partitions of height at most $N$, whose corners are labelled by $\mu$.

\sub{Evidence} Table~\ref{tab: evidence} lists what is proved and what is checked~\cite{Bullimore:PaperII}. To the orders computed, both double expansions also agree with the terms known for up to three giants, those with three giants from the bootstrap of~\cite{Bullimore:PaperI}, except $G_{21}$ and $G_{12}$ at order $t^{21}$, where they agree with each other. Since $\Xi_{\mathrm{two}}$ is symmetric under the exchange of $x$ and $y$, a proof of its agreement with $\Xi$ would establish this part of the hidden symmetry of \eqref{eq: formula} for every $N$.

\begin{table}[t]
\caption{Evidence for Conjectures~2 (M2-brane form), 3 (one-leg form) and~4 (two-leg form). The entries under ``Proved'' are restricted versions: for plane partitions with a single column of boxes, and at $p_1p_2=1$ with a prescription for the vertices. The two-leg form is checked against $\Xi(x^N)$, that is against the formula~\eqref{eq: formula}; for $N=1$ this is the index. The check listed for the one-leg form is that the dependence of \eqref{eq: formula} on $N$ has the form \eqref{eq: giant gravitons}. The checks are in exact arithmetic or at random points modulo a prime; the last is numerical.}
\label{tab: evidence}
\begin{ruledtabular}
\begin{tabular}{lll}
 & Proved & Checked \\
\hline
M2-brane & & $m\le 12$, to $Q^6$, $p_2^6$ \\
One-leg & a single column & $2\le N\le 9$, to $t^{42}$ \\
Two-leg & at $p_1p_2=1$ & $N=1$, to $t^{47}$ \\
 & & $N=2,3,4$, to $t^{40},t^{36},t^{34}$ \\
$\Xi_{\mathrm{one}}=\Xi_{\mathrm{two}}$ & $G_{01}$ & $k,\ell\le 2$ \\
\end{tabular}
\end{ruledtabular}
\end{table}

\section{VI. Asymptotics and holography}

We now turn to large $N$ and the Cardy limit~\cite{Bullimore:PaperIII}, where the index makes contact with supersymmetric black holes in AdS$_7$~\cite{Chong:2004dy,Cvetic:2005zi,Chow:2007ts,Bobev:2023bxl} and with Cardy formulae from five-dimensional effective field theory~\cite{Choi:2018hmj,Kantor:2019lfo,Nahmgoong:2019hko,Ohmori:2021dzb}, respectively. We write $p_1=e^{-\omega_1+2\pi i}$, $p_2=e^{-\omega_2}$, $Q=e^{-\omega_3}$, $x=e^{-\Delta_1}$ and $y=e^{-\Delta_2}$, with the linear constraint $\Delta_1+\Delta_2-\omega_1-\omega_2-\omega_3=2\pi i$ on chemical potentials. The shift of $\omega_1$ absorbs $(-1)^F=e^{2\pi iJ_1}$, so that \eqref{eq: index} becomes $\mathcal{I}_N=\mathrm{Tr}\,e^{-\sum_k\omega_kJ_k-\sum_a\Delta_aR_a}$, as in~\cite{Chen:2026fpe}. We use the $A_{N-1}$ index $\IA=\mathcal{I}_N/\mathcal{I}_1$.

\sub{Finite regimes} The index approaches a finite value exponentially fast in two regimes. At large $N$, for $|x|,|y|\le e^{-\pi}$, we find $\IA=(\I_\infty/\I_1)\big(1+O(e^{-cN})\big)$. For $x,y\sim e^{-1/\varepsilon}\to 0$, at fixed generic $p_1$, $p_2$ and fixed $N$, we find $\IA=1+O(e^{-c'/\varepsilon})$. Here and below, $c$ and $c'$ denote positive constants, not necessarily the same at each occurrence. Both statements hold order by order in the fugacities, and numerically at finite values.

\sub{Black hole residue} Earlier work on the thermal-circle reduction recalled in Section~III proposed that $\IA$ is, schematically, an $(N-1)$-dimensional contour integral~\cite{Kim:2012ava,Kim:2012qf,Lockhart:2012vp}, the five-sphere integral. Its integrand has a distinguished pole, where its three Nekrasov partition functions all sit at the frozen point~\eqref{eq: frozen point}. Assuming that this pole lies within the contour, $\IA=\IA^{\text{BH}}+(\text{other contributions})$, where $\IA^{\text{BH}}$ is the residue at this pole,
\begin{align}
  \IA^{\text{BH}} &=N^{-1/2}\,e^{\alpha(N^3-1)+\beta(N-1)}\,\prod_{k=1}^{3}\IA\big|_{\mathrm{dual}_k}\,, \label{eq: residue}\\
  \alpha &=-\frac{\Delta_1^2\Delta_2^2}{24\,s_3}\,, \label{eq: alpha}\\
  \beta &=\frac{\Delta_1\Delta_2\,(2\pi i\,s_1+s_2)-2\pi i\,(\Delta_1+\Delta_2)\,s_2-s_1s_3}{24\,s_3}\,. \label{eq: beta}
\end{align}
The exponents $\alpha$ and $\beta$ are as in~\cite{Chen:2026fpe}, with $s_n$ the elementary symmetric functions of the $\omega_k$. Here $\IA|_{\mathrm{dual}_k}$ denotes a copy of $\IA$ itself, given by \eqref{eq: formula} with $p_1,p_2,Q,x,y$ replaced by the S-dual fugacities $e^{2\pi i\omega_l/\omega_k}$, $e^{2\pi i\omega_m/\omega_k}$, $e^{-4\pi^2/\omega_k}$, $e^{2\pi i\Delta_1/\omega_k}$, $e^{2\pi i\Delta_2/\omega_k}$, for $\{k,l,m\}=\{1,2,3\}$. Each copy is understood as its series in the S-dual $Q$, in general only asymptotic~\cite{Bullimore:PaperIII}, to which the finite-regime statements apply order by order.

The key point is that there are regimes, at large $N$ and in the Cardy limit, where the prefactor in \eqref{eq: residue} grows exponentially while each copy approaches one of the finite limits described above.

\sub{Large $N$ regime} We call $\omega_k=0$, $\Delta_1=i\vartheta$ with $0<\vartheta<2\pi$ the Cardy point, and consider generic directions of approach to it (no ratio $\omega_k/\omega_l$ real) with $\sum_k\arg\omega_k<-\pi/2$~\footnote{For $\sum_k\arg\omega_k>\pi/2$ the complex conjugates of Conjectures~5 and~6 hold, with $-2\pi i$ in place of $2\pi i$ in the linear constraint on chemical potentials, in \eqref{eq: beta} and in the S-dual fugacities, and $-i\vartheta$ in place of $i\vartheta$.}. There is a region of size $O(1)$ with its tip at the Cardy point, reached in these directions, in which two things hold. First, $\text{Re}\,\alpha>0$, hence growth at large $N$. Second, the S-dual $x$ and $y$ all have modulus at most $e^{-\pi}$, so each copy approaches its large-$N$ limit. Assuming that the black hole residue dominates the index, up to exponentially small corrections, at generic points of a region of this kind, which we call the black hole region, we arrive at
\begin{resultbox}{Conjecture 5 (Large $N$)}
In the black hole region, at large $N$,
\begin{equation}
  \begin{aligned}
  \log\IA={}&\alpha\,(N^3-1)+\beta\,(N-1)\\
  &-\tfrac{1}{2}\log N+\gamma+O\big(e^{-cN}\big)\,,
  \end{aligned}
  \label{eq: black hole}
\end{equation}
with $\gamma=\sum_{k=1}^{3}\log\big(\mathcal{I}_\infty/\mathcal{I}_1\big)\big|_{\mathrm{dual}_k}$.
\end{resultbox}
\sub{Cardy regime} Instead, we hold $N$ fixed and approach the Cardy point itself in these directions. Again $\text{Re}\,\alpha>0$, while the S-dual $x$ and $y$ are now exponentially small at fixed S-dual $p_1$, $p_2$, so each copy approaches one. Assuming again that the black hole residue dominates, up to exponentially small corrections, we arrive at
\begin{resultbox}{Conjecture 6 (Cardy)}
At fixed $N$, as $\omega_k\sim\varepsilon\to 0$ towards the Cardy point in a generic direction with $\sum_k\arg\omega_k<-\pi/2$,
\begin{equation}
  \begin{aligned}
  \log\IA={}&\alpha\,(N^3-1)+\beta\,(N-1)\\
  &-\tfrac{1}{2}\log N+O\big(e^{-c'/\varepsilon}\big)\,.
  \end{aligned}
  \label{eq: black hole Cardy}
\end{equation}
\end{resultbox}

Conjecture~6 agrees with the Cardy expansion of~\cite{Nahmgoong:2019hko}, which fixes the orders $\varepsilon^{-3}$, $\varepsilon^{-2}$ and $\varepsilon^{-1}$. It also agrees with the Cardy formula conjectured to all perturbative orders in $\varepsilon$ in~\cite{Ohmori:2021dzb}, in the form given in~\cite{Chen:2026fpe}, except for the term $-\tfrac{1}{2}\log N$, absent there.

\sub{Checks} Conjectures~5 and~6 rest on the five-sphere integral, with assumptions about its contour and the dominance of the black hole residue. Our formula \eqref{eq: formula} and its giant graviton expansions test them independently. We sum \eqref{eq: formula} numerically, with series acceleration where needed~\cite{Bullimore:PaperIII}, and make four checks, collected in Table~\ref{tab: asymptotics}. (i)~Conjecture~5: at points of the black hole region, we compute the relative error of \eqref{eq: black hole} as a formula for $\IA$, bounded in the table. At each point it decreases at every step in $N$, and at $N=5$ it is at most $2.1\%$ of $|\gamma|$, the smallest term in \eqref{eq: black hole} there. (ii)~Conjecture~6: at points on lines towards the Cardy point, we compute the relative error of \eqref{eq: black hole Cardy}, again as a formula for $\IA$, bounded in the table. Compared instead with the full residue \eqref{eq: residue}, in which the three copies are not set to one, $\IA$ differs by a relative amount that decreases at every step towards the Cardy point on every line; the table bounds it at the last point of each line. (iii)~The five-sphere integral itself: for $N=2$, taken along a straight line together with the residues at poles selected by a fixed rule, it reproduces \eqref{eq: formula} numerically, at points where \eqref{eq: residue} is among these residues. (iv)~The copies: at points of the black hole region, the leading single-giant term $x^NG_{10}$ of \eqref{eq: giant gravitons}, evaluated at the S-dual fugacities, gives the relative deviation of each copy from its large-$N$ limit to within a fraction of that deviation.

\begin{table}[t]
\caption{Numerical checks of Conjectures~5 and~6, described in the text. The last column is an upper bound: on a relative error or difference in checks (i)--(iii), and on a fraction of the deviation in check (iv).}
\label{tab: asymptotics}
\begin{ruledtabular}
\begin{tabular}{llll}
Check & $N$ & Points & Bound \\
\hline
(i) Conjecture 5, Eq.~\eqref{eq: black hole} & 2 & 141 & $5\times10^{-2}$ \\
 & 3 & 128 & $3\times10^{-2}$ \\
 & 4 & 40 & $10^{-2}$ \\
 & 5 & 18 & $10^{-3}$ \\
(ii) Conjecture 6, Eq.~\eqref{eq: black hole Cardy} & 2 & 72 & $10^{-3}$ \\
 & 3 & 26 & $8\times10^{-3}$ \\
\quad Full residue \eqref{eq: residue}, last points & 2 & & $2\times10^{-22}$ \\
 & 3 & & $4\times10^{-9}$ \\
(iii) Five-sphere integral & 2 & 14 & $10^{-11}$ \\
(iv) Copies, single-giant term & 3 & 4 & $7\times10^{-2}$ \\
 & 10 & 4 & $2\times10^{-11}$ \\
\end{tabular}
\end{ruledtabular}
\end{table}

\sub{Holography} In M-theory on AdS$_7\times S^4$, the term $\alpha N^3$ of \eqref{eq: black hole} is minus the Euclidean on-shell action of the corresponding rotating supersymmetric black hole~\cite{Cassani:2019mms,Kantor:2019lfo,Bobev:2023bxl,Bobev:2025xan}. The term $\beta N$ should correspond to higher-derivative corrections to this action. Indeed, precisely the correction $-\beta N$ to the action has been obtained from the eight-derivative coupling $C_3\wedge X_8$ of the three-form $C_3$ to the curvature~\cite{BenettiGenolini:2026cdw}, if a localisation formula proved at two derivatives continues to hold. The factor $N^{-1/2}e^{\gamma-\alpha-\beta}$ should correspond to one-loop effects. In eleven dimensions a term $\log N$ requires a zero mode. A static black hole in AdS$_7$ has one~\cite{Bobev:2026gir}; if the supersymmetric black hole has it too, it gives $-\tfrac{1}{2}\log N$. The exponentially small corrections should correspond to wrapped M2-branes.

More important is what is \textit{not} there: the $1/N$ expansion of the logarithm of the index terminates at order $N^0$. This suggests that the on-shell action has no corrections beyond eight derivatives, as would follow from a conjecture made in~\cite{BenettiGenolini:2026cdw,BenettiGenolini:2026cyc}, and that the one-loop prefactor has none from higher loops.

Terminations of a similar kind are known or conjectured elsewhere. For the $S^3$ partition function of the M2-brane theory what terminates is not the $1/N$ expansion but the $1/\mu$ expansion of the logarithm of the grand canonical partition function, with $\mu$ the chemical potential conjugate to the rank~\cite{Marino:2011eh}. A conjecture of~\cite{Hristov:2022lcw} implies the same for its superconformal index, with a term $-\tfrac{1}{2}\log\mu$~\cite{Chen:2026fpe,Bobev:2026gir} analogous to $-\tfrac{1}{2}\log N$ in \eqref{eq: black hole}. The comparison is natural, since fixed rank in AdS$_7$ was suggested in~\cite{Gautason:2025plx} to be on an equal footing with fixed $\mu$ in AdS$_4$: both fix $C_3$ at the boundary, the ensemble natural to quantising M2-branes, rather than M5-branes, in the bulk. In four dimensions the $1/N$ expansion has been shown to terminate at order $N^0$ for the contributions to the $\mathcal{N}=4$ super Yang--Mills index that reproduce black holes in AdS$_5$~\cite{Mamroud:2022msu}.

\section{VII. Discussion}

The argument of Section~III is not special to type $A$, or to the theory without defects, and it suggests several extensions. One can add defects of codimension two and of codimension four. One can pass to the $(2,0)$ theories of the other simply-laced types, and to their twists by outer automorphisms. And one can look for similar formulae for six-dimensional theories with $\mathcal{N}=(1,0)$ supersymmetry. The results of Section~VI raise questions for the bulk. It would be interesting to derive the logarithm and the constant $\gamma$ there, and to understand why nothing follows them. We hope to turn to these topics in due course.

\section{Acknowledgements}

Claude Opus~5.5, Claude Fable~5.1 and Claude Fable~5.2 (Anthropic) were used extensively in this work, for
discovery, including that of the formula~\eqref{eq: formula}, analysis, proofs, checks and writing. The authors are responsible for the content of the paper. The work of M.B. is funded by the European Union
(ERC, SYMSPEC, 101171750). The work of R.M. is funded by the UK Engineering and Physical Sciences Research Council (EPSRC), grant EP/Z000106/1.

\bibliography{M5_SCI}

\end{document}